\documentclass{raa_twocolumn} 

\usepackage{graphicx,times}
\usepackage{natbib}
\usepackage{amssymb,amsmath}
\usepackage{enumitem}
\usepackage{tablefootnote}
\bibpunct{(}{)}{;}{a}{}{,}

\usepackage[pagebackref=true]{hyperref}

\begin{document}

\title{Markarian galaxies in the Local Volume}

\volnopage{ {\bf 20XX} Vol.\ {\bf X} No. {\bf XX}, 000--000}
\setcounter{page}{1}

\author{
Igor~D.~Karachentsev,\!\inst{1}
Serafim~S.~Kaisin,\!\inst{1}
Elena~I.~Kaisina\!\inst{1}
}

\institute{
Special Astrophysical Observatory of the Russian Academy of Sciences, Nizhny Arkhyz 369167, Russia; {\it ikar@sao.ru}\\
\vs \no
{\small Received 20XX Month Day; accepted 20XX Month Day}
}




\abstract{The Local Volume (LV) of the Universe within a radius of $\sim$12~Mpc contains eight Markarian galaxies, of which four have been resolved into stars with the Hubble Space Telescope. They are isolated dwarf late-type objects with absolute magnitudes in the range of $M_B=[-13.6, -15.8]$~mag. We compared them with other isolated late-type dwarfs in the LV having the same range of luminosities. We have found that the Markarian galaxies are characterized by moderate star formation rate (SFR) on a timescale of $\sim$100~Myr but significantly higher SFR on a recent timescale of $\sim$10~Myr. The mean surface brightness of the Markarian objects is a magnitude higher than that of other isolated LV dwarfs of the same morphological types and luminosity. Surprisingly, the average content of neutral gas in the Markarian galaxies is two times lower than in the reference sample of dwarfs. We briefly discuss possible reasons for the differences found.
}

\authorrunning{I.~D.~Karachentsev et al.} 
\titlerunning{Markarian galaxies in the Local Volume} 
\maketitle

\section{Introduction}
The First Byurakan Survey, carried out by B.~E.~Markarian (FBS; \citealt{1967Afz.....3...24M, 1989SoSAO..62....5M} and references therein), led to the discovery of 1500 galaxies with a strong ultraviolet (UV) continuum. The survey was performed on a 1-m wide-field telescope equipped with objective prisms. Subsequent studies have shown that among Markarian objects there are about 150 high-luminosity galaxies with active Seyfert nuclei. This increased the initial sample of Seyfert galaxies by more than an order of magnitude. However, most medium and low-luminosity Markarian galaxies have the UV excess due to the presence of usual active star-forming regions in them. By this property, the sample of Markarian galaxies overlaps with the blue compact dwarfs (BCD, \citealt{1981ApJ...247..823T}), Zwicky objects (Zw, \citealt{1975AJ.....80..545Z}), and the blue galaxies of the KISO Sky Survey (KUG, \citealt{1989PNAOJ...1...11T}). The morphology of Markarian dwarf galaxies is presented in \citealt{2001Ap.....44..143P}, where a detailed description of 96 dwarfs with absolute magnitudes $M_B>-17^m$ is given. Due to the large variance of their luminosities, Markarian galaxies from vastly different spatial volumes were included in their combined catalog. In this study, we aim to briefly examine basic properties of Markarian objects  located  within the nearest volume, where data on structure of galaxies and their environmental characteristics are presented in the best details. \\

\section{Local Volume Markarian galaxies} 

The most thoroughly studied part of the observable universe is the Local Volume (LV), which contains galaxies at distances $D<12$~Mpc. 
The choice of this boundary is driven by the capability of the Hubble Space Telescope (HST) to measure a distance to a galaxy using images in two filters during one 
orbital period of the telescope. Long-term HST measurements of the distances to the nearby galaxies based on the luminosity of the tip of the red-giant branch (TRGB, \citealt{1993ApJ...417..553L}) led to the creation of an exemplary and representative sample, published in the Updated Nearby Galaxy Catalog (UNGC, \citealt{2013AJ....145..101K}). 
The catalog contains data on distances, radial velocities, integrated apparent and absolute magnitudes, hydrogen masses, and star formation rates of the galaxies. 
The sample is regularly updated with new objects and is accessible on www.sao.ru/lv/lvgdb \citep{2012AstBu..67..115K}. Currently, the UNGC contains more than 1500 galaxies. 
Almost half of them have TRGB distance estimates with an accuracy of $\sim5$\%. For the remaining galaxies the distances are determined by the 
Tully--Fisher relation between rotation amplitude and luminosity (``TF\!'', accuracy $\sim30$\%, \citealt{2008ApJ...676..184T}) 
or by radial velocity taking into account local Hubble flows and using the Numerical Action Method (``NAM\!'', uncertainty $\sim25$\%, \citealt{2017ApJ...850..207S,2024Ap.....67..433K}).

\begin{table*}
\caption{Basic parameters of the eight Markarian galaxies within the Local Volume}
\label{tab:mrk_gal}
\small
\begin{tabular}{|lcrlccccrcc|} \hline

 Name      &   Type      &D    &meth   &  $M_B$  &     ${\bf SB_B}$ &    $\log L_K$&  $\log M_{\rm HI}$&     $\Theta_1$   &   $\log {\rm SFR}_{\rm FUV}$ &      $\log {\rm SFR}_{\rm H\alpha}$ \\
\hline                                                                                     
(1)        &    (2)   &     (3)  &  (4)  &    (5)   &     (6) &     (7)  &      (8)   &             (9)  &        (10) &                 (11)  \\ \hline
 Mrk 1265  &    BCD      &9.55 & TRGB  & $-$14.68 &  21.51 &   8.12     &  7.36     &        0.26   &    $-$2.20       &         $-$2.83:  \\
 Mrk 36    &    BCD      &8.67 & NAM   & $-$14.21 &  23.28 &   7.59     &  7.44     &        0.78   &    $-$1.60       &        $-$1.31 \\
 Mrk 178   &    Irr      &4.23 & TRGB  & $-$13.77 &  24.18 &   7.83     &  7.04     &       $-$0.64   &    $-$2.11       &       $-$1.98 \\
 Mrk 757   &    BCD     &12.70 & TF    & $-$15.59 &  23.19 &   8.55     &  7.73     &       $-$0.15   &    $-$1.63       &       $-$1.77 \\
 Mrk 209   &    Irr      &5.70 & TRGB  & $-$13.70 &  23.81 &   7.82     &  7.77     &       $-$1.78   &    $-$1.29       &       $-$0.92 \\
 Mrk 1329  &    BCD     &9.80  & TF    & $-$15.70 &  23.44 &   8.66     &  8.24     &       $-$0.40   &    $-$1.58       &       $-$1.19 \\
 Mrk 1335  &    BCD     &11.00 & TF    & $-$15.02 &  23.57 &   8.43     &  7.29     &       $-$1.06   &    $-$2.23       &       $-$1.65 \\
 Mrk 475   &    BCD     &11.53 & TRGB  & $-$14.82 &  22.37 &   8.18     &  6.67     &       $-$1.74   &    $-$2.05       &       $-$1.30 \\
\hline
\end{tabular}
\end{table*}

\begin{figure}
\includegraphics[width=\columnwidth]{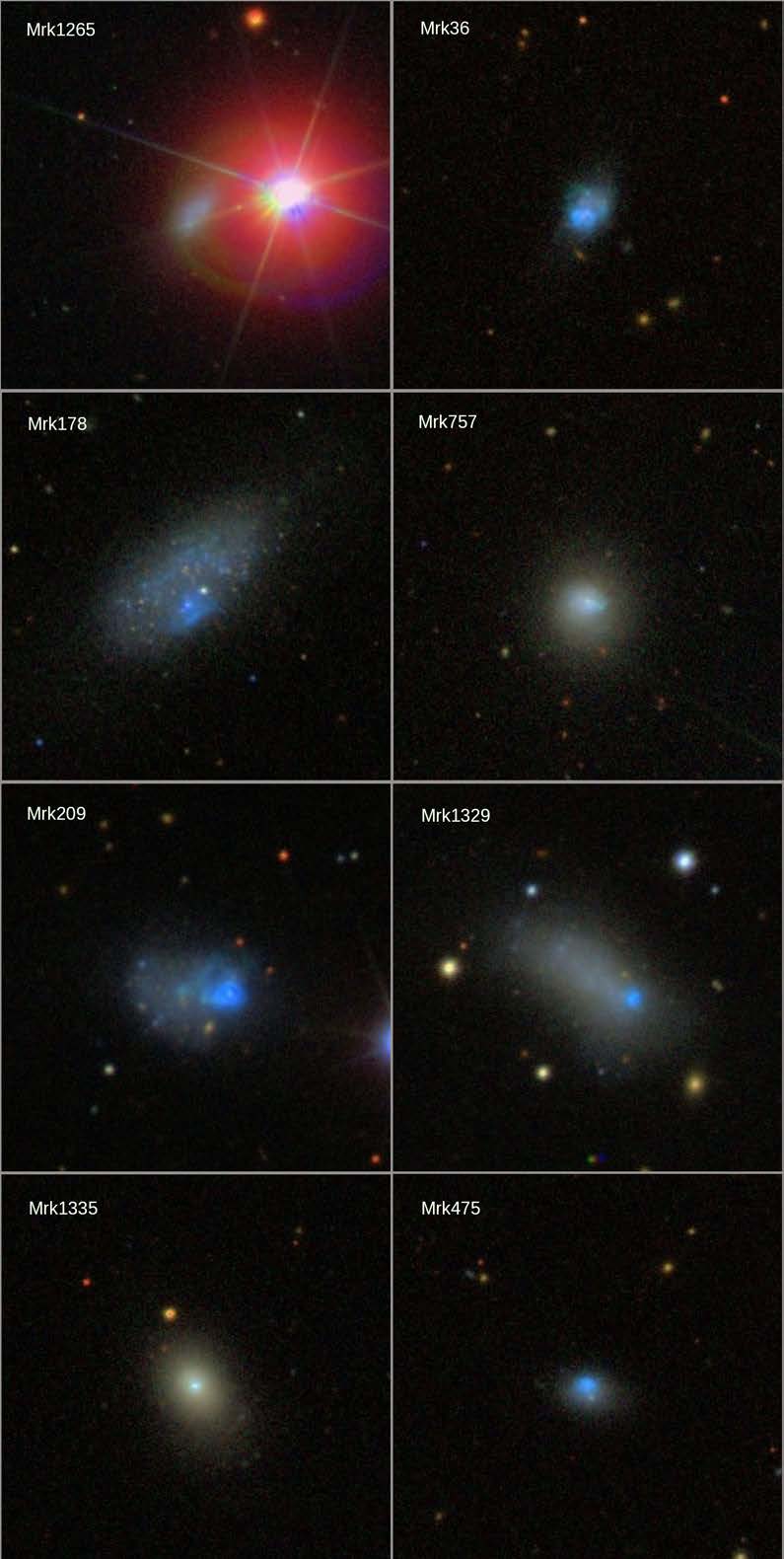}
\caption{Composite images of the eight Markarian galaxies located in the Local Volume, obtained in the g, r, and i filters from the SDSS sky survey DR18. The images are $2'\times2'$, with north at the top and east to the left.}
\label{fig:fig1}
\end{figure}

In total, eight Markarian galaxies were found to be in the Local Volume. Their main parameters  taken from the UNGC and are presented in Table~\ref{tab:mrk_gal}. The columns of the table contain: (1)~the name of the galaxy; (2)~morphological type; (3)~distance in Mpc; (4)~the distance estimation method; (5)~absolute $B$~magnitude; (6)~mean surface brightness within the Holmberg isophote (26.5 mag/arcsec$^2$ in the B band; (7)~logarithm of the integrated luminosity in the K~band in units of the sun  luminosity;  (8) logarithm of the neutral hydrogen mass in units of the Sun mass
$$log(M_{HI}/M_{\odot}) = 5.37 +2 log(D_{Mpc}) + log(S_{HI}),$$ where  $S_{HI}$ is in (Jy\,km\,s$^{-1}$), (9) the dimensionless "tidal index"
expressed via separations and masses of neighboring galaxies as described in the UNGC; its negative values correspond to the spatial isolation of a galaxy relative to neighbors;
(10)~the integrated star formation rate in units of $M_{\odot}$/yr, \citealt{2009ApJ...692.1305L}:
$$\log{\rm SFR}_{\rm FUV}= 2.78-0.4\, m_{\rm FUV} + 2\log D_{\rm Mpc},$$
determined from the apparent magnitude of a galaxy in the FUV band \citep{2005ApJ...619L...1M} taking into account the correction for Galactic extinction; (11)~integrated star formation rate ($M_{\odot}$/yr) according
to \citealt{1998ARA&A..36..189K}:
$$\log {\rm SFR}_{\rm H\alpha}= 8.98 + \log F_{\rm H\alpha} + 2\log D_{\rm Mpc},$$
determined from the $H\alpha$ line flux (erg\,cm$^2$\,s$^{-1}$) corrected for Galactic extinction. We have not included in the table the objects Mrk\,71 = NGC\,2366 and Mrk\,86 = NGC\,2537, which are H\,II regions within their host galaxies.

As follows from the data given, the Markarian galaxies in the Local Volume are dwarf late-type systems with the de Vaucouleurs types $T = 9, 10$ (BCD, Irr, Im) and have absolute magnitudes $M_B=[-13.6^m, -15.8^m]$, i.e., somewhat fainter than the Small Magellanic Cloud (SMC, $-16.5^m$). Almost all of them are isolated objects, dynamically separated from their neighbors.

\begin{figure}
\includegraphics[width=\columnwidth]{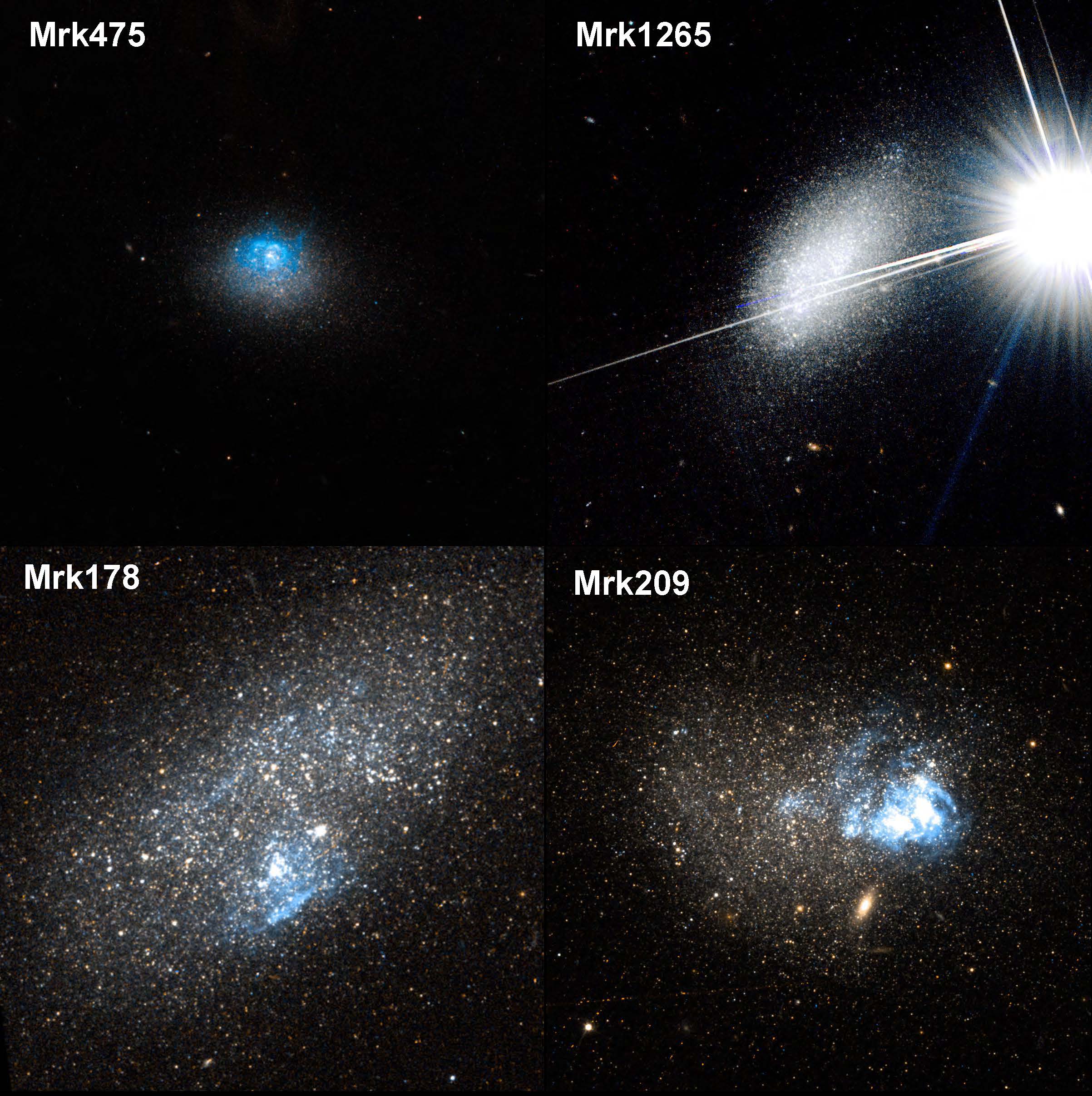}
\caption{Composite images of four Markarian galaxies obtained with the HST using the red (F814W) and green (F606W) filters. The image size is $1'\times1'$.}
\label{fig:fig2}
\end{figure}

Images of the eight closest Markarian galaxies taken from the SDSS \citep{2009ApJS..182..543A} sky survey\footnote{https://www.sdss.org/} are shown in Fig.~\ref{fig:fig1}. Images of four of them, Mrk\,178, Mrk\,209, Mrk\,475, and Mrk\,1265, were also obtained with the HST under programs GO\,8601, 10905, and 15922. They are shown in Fig.~\ref{fig:fig2}. Note that the galaxy Mrk\,1265 is located within the halo of a bright foreground star and its photometric parameters are subject to significant uncertainty.

 As can be seen from the figures, six out of eight Markarian galaxies exhibit
asymmetric features in their images. The active star formation regions, HII,
indicated with blue color,   are located on one side of the objects. \citet{2017AJ....153..132A} investigated Mrk 178 in the HI line with the Very Large Array and found that the galaxy has an asymmetric gas disc, likely caused by interaction with a gas cloud or ram pressure stripping. Also, \citet{2022ApJS..261...21Y} studied the asymmetry of HI profiles of many nearby galaxies, including four objects in Fig.~\ref{fig:fig1}, and noted that  statistically significant 21 cm profile assymetry is typical for a large fraction of low mass galaxies. 

\section{A sample of isolated sub-SMC dwarfs in the LV} 

How do the Markarian galaxies differ from other late-type dwarf galaxies of similar luminosities? To answer this question, we utilized the UNGC catalog \citep{2013AJ....145..101K} to select isolated (tidal index $\Theta_1<0$) late-type galaxies $T = 9, 10$ within the same range of absolute magnitudes $M_B =[-13.5^m, -15.8^m]$.  A total of 178 galaxies satisfy these criteria. We excluded dwarfs of the ``transitional'' type between irregular and spheroidal galaxies, objects located in zones of strong interstellar absorption, and galaxies lacking both ${\rm SFR}_{\rm FUV}$ and ${\rm SFR}_{\rm H\alpha}$ estimates. The remaining sample contains 135 galaxies, whose parameters are presented in a table available upon request.

\begin{figure*}
\includegraphics[width=\textwidth]{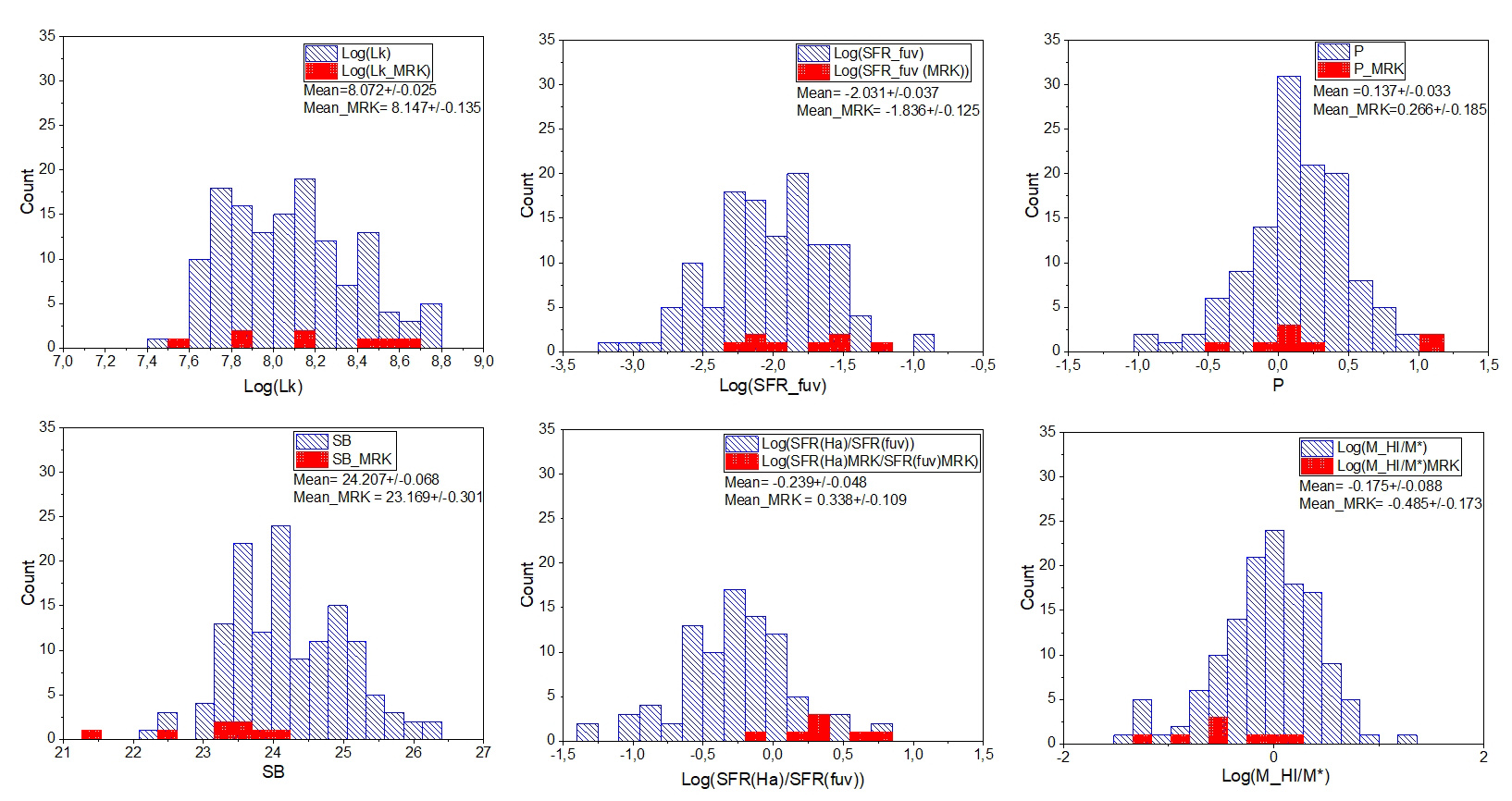}
\caption{Distribution of isolated late-type dwarf galaxies in the Local Volume by various parameters. The Markarian galaxies are highlighted in red.}
\label{fig:fig3}
\end{figure*}

The distributions by six main parameters of the isolated late-type galaxies with sub-SMC luminosity in the LV are shown in a mosaic of histograms (Fig.~\ref{fig:fig3}). The Markarian galaxies are highlighted in red. The upper panels from left to right reproduce the distributions of galaxies by K-band luminosity, star formation rate ${\rm SFR}_{\rm FUV}$, and specific star formation rate $P=\log ({\rm SFR}_{\rm FUV}) - \log(L_K/L_{\odot}) + 10.25$. It is assumed here that the stellar mass of a galaxy is expressed in terms of its $L_K$ luminosity as 
$M_*/M_{\odot}=0.6\, L_K/L_{\odot}$~ \citep{2016AJ....152..157L}, and the dimensionless parameter $P$ (``past'') reflects the ratio of the mass that could be produced with the observed SFR during the cosmological time $t = 13.8$~Gyr to the actual stellar mass of the galaxy. The lower panels in Fig.~\ref{fig:fig3} represent the distributions of the sample galaxies by the ratio of the star formation rates $\log({\rm SFR}_{\rm H\alpha}/{\rm SFR}_{\rm FUV})$, the mean surface brightness SB in the $B$ band, and the ratio of hydrogen mass to stellar mass:
$$\log(M_{\rm HI}/M_*) = \log M_{\rm HI} - \log(L_K/L_{\odot}) +0.22.$$

\begin{center}  
 \begin{table}
  \caption{Statistical parameters of the Markarian galaxies vs.~isolated LV dwarfs}
  \label{tab:mrk_stat}
  \begin{tabular}{|lccc|} \hline  
      Parameter                 &       $\Delta$(Mrk $-$ All)  &   error    &    $\Delta$/error  \\
   \hline
    $\log(L_K/L_{\odot}$)       &          $+$0.075         &     0.137  &         0.55   \\
    $\log {\rm SFR}_{\rm FUV}$         &          $+$0.195         &     0.130  &         1.50   \\
    $P_{\rm FUV}$ &          $+$0.129         &     0.188  &         0.69   \\
    $\log({\rm SFR}_{\rm H\alpha}/{\rm SFR}_{\rm FUV})$  &          $+$0.577         &     0.119  &         4.85  \\
    SB                   &          $-$1.038         &     0.308  &        $-$3.37   \\
    $\log(M_{\rm HI}/M_*)$        &          $-$0.310         &     0.194  &        $-$1.60  \\

     \hline
     \end{tabular}
     \end{table}
\end{center}

\section{Properties of the Local Volume Markarian dwarfs}

The upper right corner of each panel in Fig.~3 indicates the mean values of the parameter and their uncertainties for the entire sample of the isolated late-type dwarfs in the LV and for the nearby Markarian galaxies. Table~\ref{tab:mrk_stat} presents the difference $\Delta$ between the mean values for each parameter, its uncertainty $\sigma_{\Delta}$, and the ratio $\Delta/\sigma_{\Delta}$. The following conclusions can be drawn from these data.
\begin{enumerate}[label=(\roman*)]
\item The two samples show no significant difference in the mean luminosity of the galaxies and their stellar mass, as ensured by the selection of the objects being compared.

\item The mean integrated star formation rate ${\rm SFR}_{\rm FUV}$ over a typical timescale of $\sim100$~Myr is somewhat higher for the Markarian galaxies than for the other isolated late-type dwarfs of the same luminosity, $\Delta/\sigma_{\Delta} =+1.50$. The difference in the specific star formation rate $P$ is within its uncertainty, $\Delta/\sigma_{\Delta} =0.69$.

\item The star formation rate $SFR_{\rm H\alpha}$ characterizes the recent activity of a galaxy on a timescale of $\sim10$~Myr. The difference between the mean values of $\log(\rm SFR_{H\alpha}/SFR_{FUV})=+0.577\pm0.119$ shows that the current intensity of star formation in the Markarian galaxies is 3--4 times higher than in the other dwarfs. However, the mean star formation rates in both samples on a $\sim100$~Myr timescale differ insignificantly. Therefore, it can be assumed that a short-term burst of star formation transforms an ordinary isolated dwarf galaxy of sub-SMC luminosity into a Markarian object.

\item Among the population of sub-SMC dwarfs in the LV, the Markarian galaxies are notable for higher surface brightness,
$\Delta SB/ \sigma_{\Delta} = -3.37$.
The increased compactness of Markarian galaxies was mentioned by \citealt{1975SByuO..47....3A}, who searched for new objects with a UV excess among the most compact galaxies.

\item The average amount of neutral hydrogen in isolated late-type dwarfs with the indicated luminosity is a factor of 1.5 lower than their stellar mass. Taking into account the contribution of heavier elements, there is an approximate equality $\langle M_{\rm gas}\rangle\simeq\langle M_*\rangle$, i.e., dwarfs of this type can sustain the observed star formation rate over another Hubble time of $\sim13$~Gyr. However, the relative content of neutral hydrogen in the Markarian galaxies was found to be lower than in the control sample, which is probably caused by starbursts in them.
\end{enumerate}

\begin{figure}
\includegraphics[width=\columnwidth]{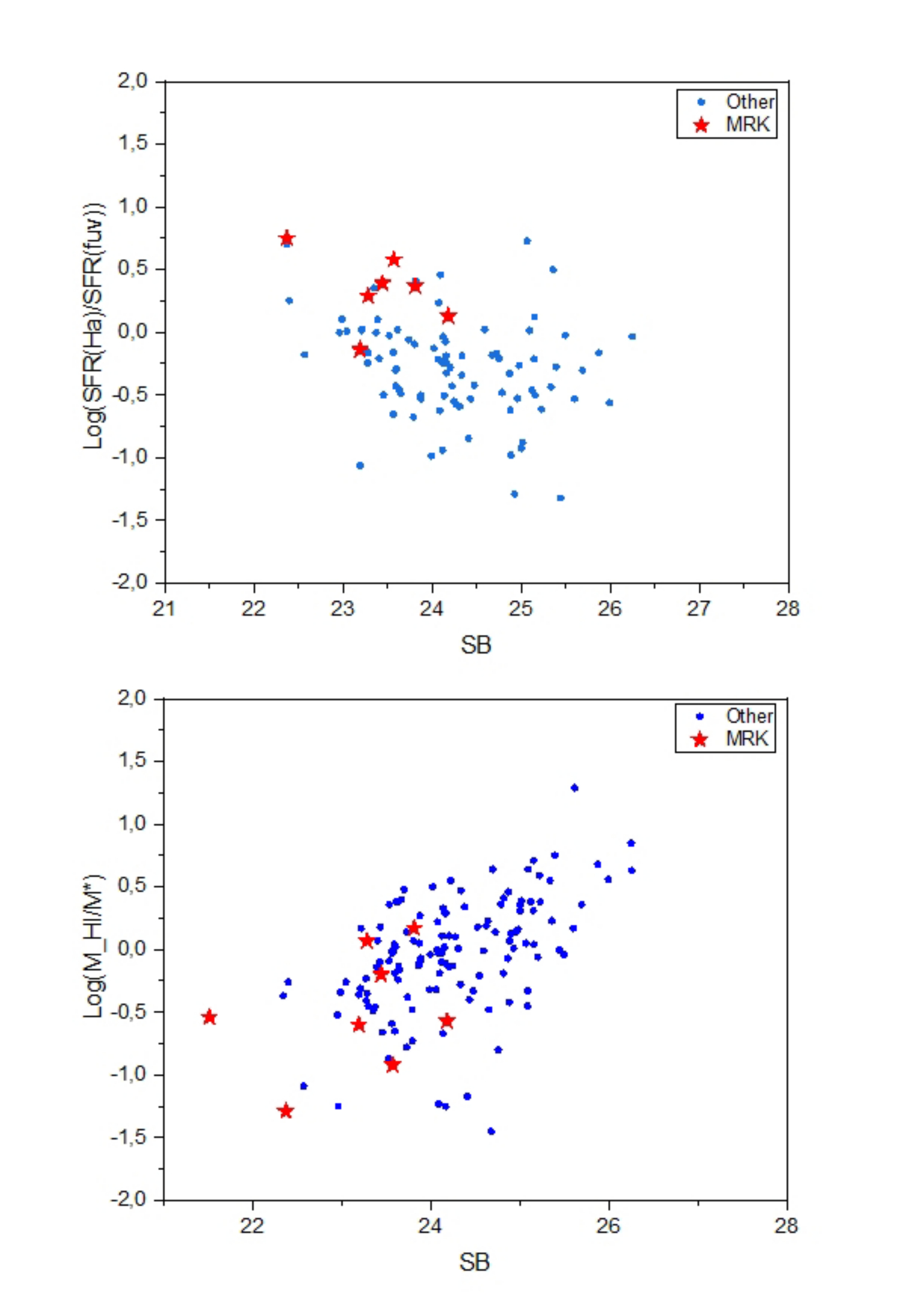}
\caption{Distribution of isolated dwarf galaxies in the Local Volume by the ratio of star formation rate measured by the H$\alpha$- and FUV-flux (upper panel) and by the ratio of neutral hydrogen mass to stellar mass (lower panel) depending the mean surface brightness. The Markarian galaxies are shown as red stars.}
\label{fig:fig4}
\end{figure}

The mentioned features of the Markarian galaxies can be seen in the two panels of Fig.~~\ref{fig:fig4}, which show the parameters $\log({\rm SFR}_{\rm H\alpha}/{\rm SFR}_{\rm FUV})$ and $\log(M_{\rm HI}/M_*)$ as functions of the mean surface brightness of the galaxies. The Markarian objects are represented by red stars, while the dwarfs from the control sample are indicated in gray.
 The galaxy Mrk 1265  is not shown in the top panel of Fig. ~~\ref{fig:fig4} because its $H\alpha$ flux was measured with a large uncertainty due to its proximity to a bright red star.

\section{Discussion}

The blue Markarian galaxies in the Local Volume are characterized by stellar masses $M_*/M_{\odot}\sim 10^8$. They tend to be located in regions with a low density of matter, where the evolution of a galaxy is determined not by interaction with its neighbors but by internal processes in the galaxy itself. The specific star formation rate on a $\sim100$~Myr timescale in the Markarian dwarf galaxies differs little from that in other isolated late-type galaxies in the LV with a similar luminosity range. At the same time, the current star formation rate on a short timescale of $\sim10$~Myr is 3--4 times higher in the Markarian galaxies than in the control sample. It might be assumed that Markarian dwarf galaxies are ordinary late-type dwarfs caught in a starburst. However, the Markarian objects are also distinguished by their compactness: their average linear diameter is half as large and the mean surface brightness is significantly higher than those of the comparison galaxies.

In addition to being highly compact, the Markarian galaxies have, on average, a lower neutral hydrogen content per unit stellar mass. Increased gas consumption during a starburst or expulsion of gas from the shallow potential well of a dwarf galaxy seem to be secondary reasons for the observed shortage of cool gas. A more likely mechanism is increased ionization of neutral hydrogen during a starburst. In this case the energy spent on ionizing H\,I with a typical mass of $\sim10^7\,M_{\odot}$ should correspond to the additional radiation energy of hot stars formed in the starburst.

\begin{figure}
\includegraphics[width=\columnwidth]{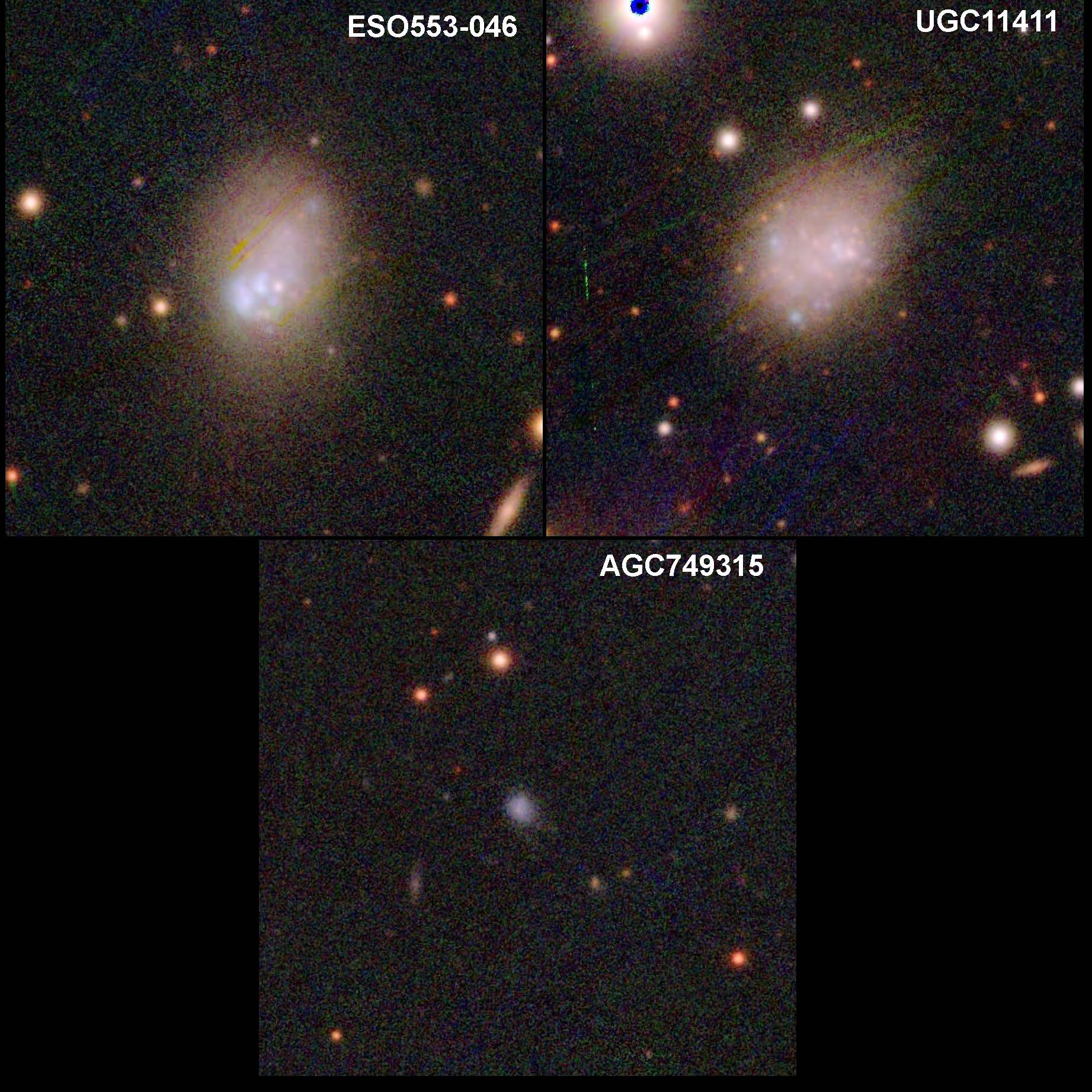}
\caption{Composite images of the blue compact galaxies ESO\,553-046 (6.7~Mpc), UGC\,11411 (6.6~Mpc), and AGC\,749315 (9.5~Mpc), not included in the Markarian survey, obtained in the g, r, and i filters from the Pan-STARRS survey. The image sizes are $2'\times2'$, with north at the top and east to the left.}
\label{fig:fig5}
\end{figure}

It should be noted that the First Byurakan Survey (FBS) does not cover the southern sky or regions with low galactic latitudes. Given that the FBS covers only one-third to one-quarter of the entire sky, one might expect that our control sample of 135 isolated late-type dwarf galaxies with sub-SMC luminosities contains approximately 30 ``hidden'' Markarian galaxies. The distributions of the control sample galaxies in the panels of Fig.~4 show that this assumption is quite plausible. Possible examples are the compact blue galaxies ESO\,553-046 and UGC\,11411 in the southern and northern skies, respectively.
 
The FBS has a photometric limit of $m_B\sim16^m$, therefore among Markarian galaxies there are no objects fainter than $M_B=-13.5^m$. However, cases of blue compact galaxies of very low luminosity are known in the literature. For example, the isolated blue galaxy AGC\,749315 has an absolute magnitude $M_B=-10.9^m$ and a linear diameter of only 0.4~kpc~ \citep{2011AJ....142..170H}. In addition, in the nearest group around M\,81, even fainter hot intergalactic H\,II regions, called ``sparks,\!'' with a ratio of ${\rm SFR}_{\rm H\alpha}/{\rm SFR}_{\rm FUV}\geq5$ \citep{2021MNRAS.506.1346K} were discovered. Images of three isolated blue compact galaxies not covered by the Markarian survey taken from he Pan-
STARRS survey\footnote{https://panstarrs.ifa.hawaii.edu/} are shown in Fig.~\ref{fig:fig5}.

In conclusion, we note that the excess of compact galaxies in the Markarian survey may be caused not only by the peculiarities of their evolution but also by observational selection, when spectral tracks of compact galaxies over the background of the night sky are recorded more reliably than images of diffuse objects.
   
\section*{Acknowledgments}

This work was supported by Russian Science Foundation grant No.~24-12-00277.  

\bibliography{RAA-2026-0555.R2}{}
\bibliographystyle{raa}

     \end{document}